\documentclass[11pt,a4paper]{article}
\usepackage[T1]{fontenc}
\usepackage[utf8]{inputenc}
\usepackage[margin=1in]{geometry}
\usepackage{lmodern,microtype}
\usepackage{amsmath,amssymb}
\usepackage{booktabs,tabularx,array}
\usepackage{xcolor}
\usepackage{hyperref}
\hypersetup{colorlinks=true,linkcolor=blue!45!black,citecolor=blue!45!black,urlcolor=blue!45!black,pdftitle={When Parsing Success Is a Failure: Evidence Attribution and Targeted Ablations in Scholarly PDFs},pdfauthor={Dmitrijs Kravcenko and Elina Dermaka}}
\newcolumntype{Y}{>{\raggedright\arraybackslash}X}
\newcommand{\doi}[1]{\href{https://doi.org/#1}{\nolinkurl{#1}}}

\title{When Parsing Success Is a Failure:\\Evidence Attribution and Targeted Ablations\\in Scholarly PDFs}
\author{Dmitrijs Kravcenko\\
\small Stockholm School of Economics in Riga
\and
Elina Dermaka\\
\small Luminosity SIA}
\date{15 November 2026}

\begin{document}
\maketitle

\begin{abstract}
In processing a scholarly PDF, a pipeline assigns metadata and content-availability properties to the supplied document on the basis of observations which may concern different objects, publication events or page regions. We examine the evidence required for these assignments through cases encountered during validation, paired comparisons of extraction checks and preprocessing policies, and a comparison with an established parser. In eight articles where readable publisher material surrounds image-based body pages, native extraction, understood here as reading text encoded in the file, satisfies document-wide quantity and surface-quality checks despite omitting the article body. Directing the content check at the article pages withholds native acceptance in all eight cases and flags none of eight comparison documents. Applying two retention policies to the same eleven optical character recognition (OCR) responses then isolates a loss after recognition, where conversion of the responses into text removes publication evidence, including a digital object identifier (DOI) in a first-page header; two differences in subsequent registry outcomes are reported as observations from sequential live requests. To examine the contribution of extraction itself, a comparison involving 69 PDFs finds that GROBID matches 23 printed titles exactly in a 24-document subset selected by input hash, compared with twelve matches from a native layout heuristic, and original synthetic PDFs reproduce successful processing with an unrecovered article body under the tested configurations. These evidence requirements inform an assertion-level model that relates a proposed value or availability claim to its target and scope through checks of evidence binding, role and support. The analyses establish the examined mechanisms and individual check outcomes, with the combined policy's effect on assignment error, coverage and acquisition cost remaining to be evaluated.
\end{abstract}

\section{Introduction}
\label{sec:introduction}
Despite contemporary academic publishing being a relatively concentrated industry, with only a handful of major publishing houses carrying a substantive quantity of scientific journals, the evolution of journals throughout, in some cases, over a century of technological change in the publication medium leaves us with a peculiar challenge in the digitized world of today. While to a human eye there is clear difference between a scanned copy of a pre-digital manuscript and much less of a clear difference between a manuscript published in early 2000s and, for example, early 2020s, to a machine `eye' the diversity of formats, conventions and standards is much more obvious and significantly more confusing, especially when reliable content extraction is concerned. A scholarly PDF can contain identifiers and titles for its figures and cited works alongside the metadata of the current article, so a pipeline assigning bibliographic fields must determine which object each recovered observation describes. A figure DOI, for instance, may resolve to a valid component record whose relationship to the parent article requires examination, while a title match may retrieve a later publication of the same work with a different year or venue. The representation assembled by a PDF-ingestion pipeline also includes assumptions about the content available to later processing, which can depend on text that the extractor has recovered from different parts of the source. In the incidents examined here, publisher cover sheets and download notices provide enough readable text to satisfy general extraction checks even though the article body is unavailable to native extraction.

The question pursued in this paper concerns what evidence is required in order to assign a recovered value or a content-availability property to the supplied document, taking its object and version as the point of reference for observations about related publications or components. We pursue this question through analyses of whether readable publisher material can satisfy a body-availability check and whether filtering the blocks returned by optical character recognition (OCR) removes evidence needed for metadata assignment. Since both concern the use of recovered observations, a comparison of extraction components is also needed to examine how much disagreement with printed fields can be addressed through extraction itself. We compare GROBID (GeneRation Of BIbliographic Data)~\cite{grobidsoftware}, an established parser that organizes scholarly PDFs into structured text and bibliographic fields, with a native heuristic using extracted text and layout cues, omitting OCR and external metadata enrichment from both configurations so that source-field agreement is assessed independently of publication-record reconciliation. The cases arose during validation of a scholarly-document collection, with audio summarization providing one setting in which missing source content became apparent; Appendix~\ref{app:downstream} considers the subsequent script-to-audio check as a downstream application of the representation examined here.

For these assignments, we develop an assertion-level model in which an admission policy specifies the evidence required to accept a proposed value, and an unresolved check identifies what further extraction or record reconciliation would need to supply. The model combines provenance, which records the origins and transformations of evidence, with entity resolution, which examines whether records refer to the same object, applying both to the roles of regions within a PDF.

The remainder of this paper is structured as follows: Section~\ref{sec:related} positions the research questions within prior extraction and metadata work, before Section~\ref{sec:contract} sets out the model used to consider the identity cases in Section~\ref{sec:cases}. The analyses in Sections~\ref{sec:study} and~\ref{sec:projectionstudy} examine body availability and OCR serialization, followed by the parser comparison in Section~\ref{sec:comparison}; Section~\ref{sec:implications} develops the consequences for evidence requirements across ingestion stages, and Section~\ref{sec:limitations} considers the scope of the comparisons and the evaluation needed for a combined policy.

\section{Literature review}
\label{sec:related}
Recovering content from scholarly pages supplies observations that can subsequently be used to retrieve publication records and assign bibliographic fields. Existing work addresses both the infrastructure for these operations and the assessment of their outputs, with approaches differing in the source content they make available and the records or annotations against which they evaluate it. The relationship between recovery, representation and evaluation provides the basis for considering the systems below.

\subsection{Document conversion and extraction infrastructure}
Producing a structured document from a PDF requires recovery of its content together with assignment of that content to logical components, such as paragraph text or a figure caption. A conversion pipeline can combine these operations within one system, while an extraction framework can coordinate separately installed components that perform them~\cite{docling,pdfmef}.

Of existing solutions, Docling addresses the conversion of visually organized documents by combining layout analysis, which identifies page regions, with table recognition, which recovers the organization of cells, and optional optical character recognition (OCR) for text contained in images~\cite{docling}. These operations supply observations from which the system assembles reading order and structural labels such as titles or captions, allowing subsequent processing to use recovered text in relation to its assigned role. Whether this conversion can be carried out without sending documents to a remote service also depends on how the models are made available: Docling can execute locally with models downloaded in advance, so offline use requires those files to be included in the installation and remains subject to the selected models' licences~\cite{doclingsoftware}.

Where an application relies on several specialized extractors, PDFMEF provides interchangeable interfaces through which their outputs can be brought together for semantic search and knowledge-base construction~\cite{pdfmef}. These outputs include bibliographic headers, meaning the title, author and publication fields near the beginning of an article, as well as citations and other document content. Because the interfaces separate these operations, a header extractor can be replaced independently of the wider pipeline, with the selected combination of components determining execution speed and resource requirements. The same arrangement makes the external components part of the installation: header extraction uses a separately installed GROBID service, while citation extraction requires compatible external tools whose configuration must also be maintained~\cite{pdfmefsoftware}.

As for GROBID itself, the bibliographic-header service used by PDFMEF is part of a system that also parses the full text of scientific publications into Text Encoding Initiative (TEI) XML, a structured format whose labelled elements distinguish article metadata, body text and bibliographic references~\cite{pdfmefsoftware,grobidsoftware}. Optional coordinates connect extracted elements to locations in the source PDF, allowing an application to examine the page region from which a field was recovered~\cite{grobidcoords}.

GROBID's consolidation service uses the extracted fields to find external bibliographic records, including Crossref, from which it can complete metadata and recover identifiers~\cite{grobid}. This enrichment extends the available information beyond the supplied pages and can replace preprint metadata with that of the published version. Agreement must therefore be considered against the intended reference, which may describe either the supplied version or the later publication~\cite{grobidoperations}.

The model configuration also affects what GROBID extracts and the resources needed to run it: the lightweight conditional-random-field (CRF) package omits the larger package's additional deep-learning models, which can improve selected extraction tasks while increasing memory demand or CPU processing time~\cite{grobidoperations}. Results obtained with these configurations consequently refer to different combinations of models. The input and output procedures impose further conditions on their use, since textless PDFs require prior OCR and conversion of canonical TEI output into Markdown or JSON can simplify or discard coordinates and bibliographic detail. An application needing source-level traceability must therefore preserve the relevant information through that conversion~\cite{grobidoperations}.

Within GROBID's full-text pipeline, units of encoded text are considered together with font and coordinate information, after which successive models assign them to logical document structures~\cite{grobidprinciples}. Because character recovery and structural assignment occur through different operations, figure or table content can enter paragraph text even where the characters themselves have been recovered successfully~\cite{masking}. Foppiano, Khamassi and Gupta address this mixing at the point where text is supplied to the body model, using layout-guided masking to exclude detected figure and table areas and a routing step to make their text available to the existing figure and table models; detected headers, footers and page numbers are discarded~\cite{masking}. Varying masking and routing separately allows their comparisons to attribute the body-text gain to masking, while showing how routing preserves figure and table extraction after those regions have been excluded from the body input. These results concern born-digital English PubMed Central articles with valid text streams and matching structured reference documents, leaving scanned inputs outside the comparison; within that population, the relationship between publication period and publisher composition further limits attribution of corpus differences to either factor~\cite{masking}.

\subsection{Evaluation and preprocessing}
Separating character recovery from structural assignment also affects how a parser's output is compared with a reference, since disagreement can arise from missing content or from a different organization of the recovered material. Evaluation frameworks determine which of those differences count as errors, subject to the source regions made available through preprocessing. The resulting score therefore depends on both the representation supplied to the task and the distinctions made by its reference.

OmniDocBench addresses restricted document coverage and coarse evaluation in earlier parsing benchmarks through annotated page content across nine source categories, with assessments of text and document structure~\cite{omnidocbench}. Its element-level annotations allow paragraph-text results to be examined apart from recovery of tables or formulas, specifying the content to which each score refers. The sampled pages further delimit that reference by comprising English, Simplified Chinese and mixed-language material. Public data and code permit independent re-evaluation within this sample, but running the comparison also requires parser predictions in a compatible format and, for some metrics, additional graphics or TeX resources. Reproduction thus depends on access to the annotations together with the resources required by the selected evaluation path~\cite{omnidocsoftware}.

Where source content has been retained but the output follows a different reading path or table representation, SCORE uses adjusted edit distance and tolerant alignment to reduce penalties for those differences~\cite{score}. To distinguish reorganization from a change in content, its token diagnostics assess missing or added words independently of order, leaving word placement to the alignment and hierarchy assessments. Results obtained through these comparisons remain specific to the evaluated prompts and configurations; their reproduction also depends on two proprietary datasets that were unavailable at publication, preventing independent reconstruction from the method description alone~\cite{score}.

Preprocessing determines which source content reaches an evaluation or downstream task in the first place. In web retrieval, Roy, Mitra and Ganguly examine the underreported removal of markup and metadata before documents are indexed for search~\cite{roy}, finding that an identical filtering operation can improve one retrieval configuration and reduce another's effectiveness. That dependence on the retrieval model and collection makes the preprocessing configuration part of what must be specified to reproduce the score. Application of comparable filtering to PDF transcription or bibliographic recovery must, in turn, be assessed against the references for those tasks, since the measured endpoint in their study is web retrieval.

\subsection{Publication records and provenance}
Using recovered fields to retrieve external publication records introduces a relationship between the source document and a candidate record that must itself be assessed. Record-linkage methods examine whether records describe the same entity, with registry relationships providing connections among records and provenance models recording the origins of their values~\cite{grobid,binette,prov}. These approaches address how a recovered observation becomes associated with a publication and how that association can be traced.

Binette and Steorts consider methods for identifying records that refer to the same entity, including applications in author disambiguation and citation networks~\cite{binette}. Once records have been linked, canonicalization selects values for a representative record, allowing uncertainty in the match to propagate into several fields and the analyses that use them. Methods differ in their treatment of this uncertainty and in the computational resources and training data they require, so their applicability to a collection depends on both the available evidence and the means of processing it~\cite{binette}.

Crossref makes deposited scholarly metadata available through a public application programming interface (API) that software can use without account registration, while its relationship schema allows a record to describe connections to other research objects~\cite{crossrefapi,crossref}. A typed relationship can identify a translation or a review of another work, giving the client a reason for the connection as well as a related identifier. The applicability of that information depends on what has been deposited: Crossref checks that a related DOI exists, establishing the existence of the registered target without verifying the claimed relationship, while non-DOI targets are not verified. Because automated consolidation uses the metadata actually returned under these deposit conditions and is also subject to service responses and request limits, an account of a matching decision requires the responses used as well as the API query that requested them~\cite{crossref,grobid}.

For fields brought together from linked records, the W3C Provenance Data Model (PROV-DM) provides a shared vocabulary connecting source entities to the activities that produced or transformed them, together with responsible agents and derivation relationships~\cite{prov}. A bibliographic field can retain its link to the registry response from which it was selected, enabling a later assessment to trace the field through the recorded operations. How much of that history can be examined depends on the identifiers and operations preserved by the producing system. The history supplies a basis for evaluating the field's use, with domain-specific criteria still needed to determine whether its value applies to the document being described.

\section{An assertion-level model of PDF ingestion}
\label{sec:contract}
The conversion and linkage operations considered in Section~\ref{sec:related} supply observations and candidate records whose assignment to a document depends on further interpretation. We represent each assignment explicitly, using an admission policy to identify the source observations and comparison rules required for acceptance. In this way, assessment considers the proposed value together with the grounds on which it is attributed to the document being processed.

\subsection{Targets and assertions}
By an observation we mean recovered text or a registry field considered together with the PDF or response from which it came and its location within that source, such as a page region or named metadata field. Where available, the structural label and producing operation are also retained, so that later checks can distinguish words in an article's byline, the author list accompanying its title, from identical words in a citation. Assigning a recovered DOI as the article's identifier then proposes a relationship between that located evidence and the target it is meant to describe. We refer to such a proposed assignment of a value or an availability property to a specified target as an assertion, represented as
\begin{equation}
 c=(o,v,f,x,s),
\end{equation}
where $o$ identifies the target object, such as an article or a separately registered figure, and $v$ identifies the relevant version or publication, such as an accepted manuscript or a journal reprint. The field or proposition is specified by $f$, its proposed value by $x$, and the extent of the claim by $s$. A date assignment must specify the event represented by $f$, such as manuscript receipt or journal-issue publication, alongside the publication identified by $v$, because both dates can legitimately occur on the same article.

As far as content availability is concerned, the scope must also identify the representation being assessed, written $s=(r,U)$, where $r$ denotes a particular extraction or serialized output and $U$ specifies the source regions whose recovery is claimed. The record for $r$ therefore includes the actual output and its source PDF, together with the extraction configuration and any subsequent selection or normalization of text, with an output checksum or persistent artifact identifier distinguishing results produced under the same configuration. Native and OCR outputs from one PDF are assessed separately because agreement on the source bytes alone supplies no grounds for transferring an availability judgment between them, while an acquisition that returns no representation leaves the requested assessment unresolved.

Given the available observations $E$ and a declared policy $\Pi$, the assessment evaluates $B_\Pi(E,c)$ for the binding of the proposed evidence to the intended object and version, $R_\Pi(E,c)$ for compatibility between the evidence's role and the assignment, and $S_\Pi(E,c)$ for agreement with the proposed value and coverage of its stated scope. Binding examines which object the observations concern, while role examines what those observations describe within that object; support assesses the value or extent against the evidence that the policy permits for that purpose. The checks can use shared observations and can depend on one another, with those dependencies recorded explicitly.

\subsection{Specifying an admission policy}
In order for an admission policy to be applied consistently, the target and field interpretation must be specified before candidates are assessed, including the publication event intended by a date or the source regions required for a content claim. Each check then requires a statement of which observations permit a pass and which conditions establish a failure, together with the relevant normalization, comparison thresholds and prerequisite checks. Where observations conflict, the policy must specify how a source-priority or reconciliation rule resolves the disagreement, leaving the assessment unknown when no declared rule supports a decision. For a comparative evaluation, these requirements are fixed before the evaluated outcomes are inspected, so that the rules applied to an observation remain consistent throughout the comparison.

A policy assessing a journal-issue year from a PDF, for example, can require that the proposed year agree with a dated statement carrying a journal-issue label, whose source location connects it to the article being described. A received-date label identifies another event and therefore disqualifies that observation for the proposed assignment, while a year with no interpretable label leaves its role unresolved. For gross body presence, the corresponding policy must identify which article regions are expected to contribute text and how publisher notices are excluded from those contributions; the rule in Section~\ref{sec:study} supplies a particular disqualifying condition for near-absence, with complete recovery remaining unestablished when that condition is not detected. In each case, the distinction between sufficient evidence, a disqualifying observation and an unresolved assessment is recorded through the check's outcome of \emph{pass}, \emph{fail}, or \emph{unknown}, together with the relevant observations and a reason. Table~\ref{tab:audit} sets out the questions asked by those checks and examples of failure or uncertainty, while the field-specific policy supplies the concrete comparisons required to decide among the outcomes.

\begin{table}[tb]
\centering
\caption{Assessment questions for binding, role and support, with examples distinguishing an observed disqualifying condition from an unresolved assessment. A pass requires the positive evidence declared for the particular field and scope, while overlapping reasons retain their shared source observations.}
\label{tab:audit}
\small
\begin{tabularx}{\linewidth}{p{0.16\linewidth}YY}
\toprule
Check & Question and required comparison & Failure or unresolved condition\\
\midrule
Binding ($B$) & Do the observations concern the intended object and publication? Compare the source context with the candidate record and any required component or version relationships. & Evidence identifying a different target can establish failure; a parent link without the required PDF-to-parent corroboration leaves binding unknown.\\
Role ($R$) & Do the observations describe the requested field or region? Compare the printed or structural context with the role required by the policy. & A received-date label disqualifies its use as issue-date evidence; a date whose role cannot be established leaves the check unknown.\\
Support ($S$) & Does admissible evidence substantiate the value and extent claimed? Apply the declared value comparison or coverage check within that scope. & A source-field discrepancy or demonstrated omission can establish failure; a comparison lacking the required observations or premises remains unknown.\\
\bottomrule
\end{tabularx}
\end{table}

\subsection{Dispositions, overlapping checks and reassessment}
For a proposed assertion, the admission policy combines those check outcomes as
\begin{equation}
 A_\Pi(E,c)=
 \begin{cases}
 \text{admit},& B_\Pi=R_\Pi=S_\Pi=\text{pass},\\
 \text{withhold},& \text{fail}\in\{B_\Pi,R_\Pi,S_\Pi\},\\
 \text{defer},& \text{otherwise}.
 \end{cases}
 \label{eq:admission}
\end{equation}
where admission requires all three checks to pass, withholding follows an observed disqualifying condition, and deferral records the remaining unresolved assessments. Withholding rejects the proposed assignment on its present evidential basis, so it does not assert that the underlying value is necessarily false or that the field cannot be resolved through another observation. A request failure that supplies no evidence for a required check instead leaves that check unknown, producing deferral when the other checks contain no disqualifying condition. Each disposition is recorded against the policy version and the observations available at that assessment.

An article whose identity has been corroborated may still supply only a statement labelled ``received'', with its year proposed as the journal-issue year. Under the date policy above, the statement's connection to the intended article permits binding to pass, while the difference between the observed and requested events causes role to fail. Support for the issue-year value remains unknown in the absence of an issue-date observation, even where receipt and publication happened to occur in the same calendar year. Accordingly, the assignment is withheld on the grounds of its evidential role, while recovery of a labelled publication date could support a subsequent assessment without requiring the corroborated article identity to be discarded.

The binding, role and support checks can draw on a shared observation, as when a date concerns another publication and also refers to an event excluded by the requested field. Each established mismatch is then recorded with its source locator, identifying both the reasons for withholding the assignment and their common evidence. A check that depends on a premise which has not passed remains unknown unless other observations establish its outcome, and the dependency is retained regardless of that outcome. This record permits reassessment of the individual reasons without automatically carrying failure from one check into another or counting repeated use of an observation as independent corroboration. Where observations conflict, their record also retains the rule, if any, used to resolve relevance or priority.

Reassessment proceeds from the condition recorded for an unresolved assignment: a labelled publication statement can address a date's role or value, but a source-to-record mismatch calls for reconsideration of the candidate or its relationship to the publication. When several conditions remain unresolved, the record identifies the evidence needed for each without prescribing a uniquely optimal acquisition order. To make those reasons inspectable, source identifiers and locators, meaning page or field references, connect the assessment to observations that can be found again, alongside the versions of the checks and input-preparation operations. The admission rule expresses this procedure without assigning calibrated confidence to its outcomes; Section~\ref{sec:limitations} addresses the empirical scope of the constituent checks and their combination.

\subsection{Applying the model across extraction and lookup}
For an identifier assignment, the object registered under a digital object identifier (DOI) must be connected to the document being processed. A figure's explicit relationship to its containing article supplies a parent candidate, but the input may be citing that figure from another work, leaving the candidate's applicability to be examined. A comparable distinction arises when a chapter title appears in a report's contents: the entry records containment, and attribution of the chapter's metadata to the entire file requires evidence that the input represents that chapter. In both instances, the recovered relationship supplies a candidate whose connection to the target remains part of the assessment.

For an assertion that specified body regions were recovered, the target identifies the supplied document and $s=(r,U)$ identifies the output and source regions under assessment. Binding connects the output to the PDF, role distinguishes article regions from publisher material, and support examines whether the required article content is present. This division allows an identity assignment to retain evidence from a located title or DOI even when an availability assertion about native output is withheld because visible article text is absent. The page-aware check in Section~\ref{sec:study} assesses one such condition after publisher notices are removed. An OCR output from that source must be assessed against the declared regions and coverage criterion in its own right, since the availability judgment concerns the identified representation.

A task-specific projection selects and arranges source observations for a particular purpose, such as counting substantive body words or extracting bibliographic fields; we write $E_{\mathrm{raw}}$ for the observations before selection and $P_g(E_{\mathrm{raw}})$ for the projection prepared for goal $g$. During serialization, meaning conversion of structured blocks into text supplied to a task, removal of a block containing the only observed DOI leaves a metadata assignment without its identifier evidence. Reassessment is then required for that assignment even if the remaining text supports another downstream use. A projection contract specifies the observations and locators needed by each assertion, allowing first-page publication text to be excluded from body word counts with its location and role still preserved for the identity checks that use it.

A change in projection produces another representation, so the availability record must identify the output checked and its relationship to the source regions. A bibliographic assertion can retain its target and proposed value through that change, but its assessment must record which supporting observations remain available and which have been excluded. The record must also distinguish acquisition of observations from the properties subsequently checked: acquisition status concerns whether an operation supplied the needed evidence, page accounting checks the requested labels and their order, and transcription coverage requires examination of the content within those segments. This attention to supporting premises extends to fields derived from one registry record, whose later validation inherits the common source-binding assessment.

\section{Identity and role failures in practice}
\label{sec:cases}
Bibliographic metadata, such as a publication's title, author names and year, can be recovered from the supplied PDF or obtained from a registry record describing a registered work. Because the same PDF can also name figures, supplements and cited publications, a recognized identifier or matching title may lead to a valid record for an object other than the one represented by the file. In the absence of a person available to verify every result, the circumstances in which those values occur must therefore form part of the evidence used to accept their assignment to the document.

The distinction in Section~\ref{sec:contract} between binding, role and support provides a way to examine those circumstances: binding connects evidence to the intended object and version, role concerns what an observation describes, and support concerns the proposed value and scope. Each example below follows the document features that make an assignment ambiguous through the parser or lookup decision they can affect, identifying the source evidence relevant to resolving it. Appendix~\ref{app:reproduction} specifies the observations underlying these case analyses.

\paragraph{A figure DOI within an article.}
A digital object identifier (DOI) makes a registered object available for lookup, although the object concerned may be a figure as well as a whole article. In \emph{Does Time Really Slow Down during a Frightening Event?}, for example, the extracted text contains \texttt{10.1371/journal.pone.0001295.g001} and \texttt{10.1371/journal.pone.0001295.g002}, identifying figures within the article \doi{10.1371/journal.pone.0001295}. Where an extractor assigns the first resolvable DOI to the supplied document, accurate recognition can consequently attribute a figure's identity to the article, with a successful lookup confirming that the figure record exists. Crossref, the scholarly registry discussed in Section~\ref{sec:related}, provides a route from that record to its containing article through the relationship field \texttt{is-component-of}, whose value in the figure metadata is the parent article's DOI~\cite{crossrefapi}. This relationship makes an article candidate available when extraction has recovered the figure identifier without the article identifier, while its applicability to the supplied PDF still depends on the connection between that PDF and the parent. Another document could cite the same figure and thereby expose the same parent relationship, so the parent's title and publication details must also be compared with the supplied source. It is this remaining PDF-to-article connection that the binding question in Section~\ref{sec:contract} addresses, even where the registered component relationship is correct.

\paragraph{Supplement metadata with plausible article details.}
Supplementary material can likewise be registered independently so that it can be identified and retrieved separately from its parent article. The PDF of \emph{The Psychological Effects of Meditation: A Meta-Analysis}, for example, carries \texttt{10.1037/a0028168.supp}, which Crossref resolves to a record titled \emph{Supplemental Material for The Psychological Effects of Meditation: A Meta-Analysis}. Since that record's authors and publication details agree with those of the parent work, an automatic rule checking author and year after DOI resolution can assign the supplement title to the article on the basis of apparently consistent metadata. The relevant distinction concerns the registered object: in this convention, the trailing \texttt{.supp} identifies attached material separately from the article registered as \doi{10.1037/a0028168}. Correct author and date fields therefore leave article binding unestablished under Section~\ref{sec:contract}, while use of the suffix to obtain an article candidate depends on knowing what that particular convention means; extending that interpretation to other DOI endings would require equivalent supporting evidence. If the supplement record is nevertheless adopted, a citation checked against that same record can reproduce the mistaken assignment exactly. Section~\ref{sec:implications} develops this dependence of later validation on the earlier record selection.

\paragraph{A chapter title in the contents of a report.}
The April 2026 IMF \emph{Fiscal Monitor} places \emph{Fiscal Policy under Pressure: High Debt, Rising Risks} on its cover and repeats that wording in the title of its first chapter. A search for the cover title can retrieve a Crossref record labelled \texttt{book-chapter}, identifying a separately registered part of a containing publication, whose title begins with ``Chapter 1''. The chapter's independent registration makes it retrievable in its own right, and its heading also occurs in the PDF's contents with the page on which it begins. A rule corroborating the candidate through title occurrence will consequently find the matching words in the opening text even when the supplied file contains the entire report.

The page number accompanying that contents entry locates the named chapter within the report, supplying context for the role of the matching words. Under Section~\ref{sec:contract}, this context distinguishes a reference to a component from a heading identifying the document, with binding also requiring examination of whether the file contains the chapter or the report as a whole. Adopting the chapter record for the entire report would change the bibliographic scope despite a genuine title match. Collected volumes and multi-part reports can present the same circumstances when their opening pages list separately registered components, because those title occurrences describe containment within the file.

\paragraph{A title shared by different publications of a work.}
Wallace and Benson's 1972 \emph{Scientific American} article \emph{The Physiology of Meditation} presents a further difficulty, in that a title search can match its PDF to a record for the 1989 reprint in \emph{Mind of Winter}. Reprinting preserves the title while placing the work in another publication context, so a title search used after an unresolved printed identifier can find the work without distinguishing which publication the supplied PDF represents. In this case, the source names \emph{Scientific American} and 1972, with \doi{10.1038/scientificamerican0272-84} identifying that earlier publication and the reprint's DOI absent from its text. Those observations supply the distinction that the shared title leaves unresolved, because adopting the reprint record would transfer its year and venue across the publication boundary examined by the object-and-version binding check in Section~\ref{sec:contract}. A citation generated from the adopted record could then agree with it without ever comparing the selected publication with the PDF, carrying the unresolved assignment into later validation. By extension, the same publication relationship requires examination where a preprint, circulated before formal publication, or an accepted manuscript shares its title with a later journal record, even after the underlying work has been recognized.

\paragraph{A cover title merged with its publisher's description.}
A layout heuristic ranking title candidates by the position, adjacency and length of text blocks can favour a short title combined with nearby publisher wording. The World Bank's \emph{Commodity Markets Outlook, April 2026} sets the three words of its main title across several cover lines alongside ``A World Bank Group Report'', so combining those lines produces \emph{Commodity Markets Outlook A World Bank Group Report}. A minimum word count can favour the longer candidate, yet removing the descriptor can put the three-word title below the threshold and leave longer copyright-page prose eligible for selection. Because the combined phrase is readable and consists of genuine source words, quantity and character-quality checks can accept it without establishing the title boundary.

The report also supplies a statement introduced by ``Please cite the work as follows'', naming the institution, year and full publication title in an explicitly bibliographic context. That stated purpose provides evidence for the role assessment in Section~\ref{sec:contract}, beyond the fluency of descriptive cover wording. A series label or issuer description beside another short title can create comparable ambiguity, since adopting the combined phrase carries the unresolved boundary into subsequent matching and citation tasks.

\paragraph{An abbreviated embedded title and a cited DOI in a book.}
A PDF's file properties can contain an embedded title, stored separately from the printed page text and retrievable without reconstructing the title-page layout. In \emph{Hot Connections: Why Sexual Platforms Matter}, that field contains only \emph{Hot Connections}, although the formal title page also prints the subtitle, so accepting the embedded value as complete would omit part of the visible title. The same PDF contains a journal DOI in its acknowledgments, identifying a cited work which a rule accepting the first recognizable DOI could attribute to the book. Accurate recovery of these strings leaves two questions whose resolution depends on where they occur: the formal title page supplies the longer title within its title and author-list boundaries, while the acknowledgments place the journal identifier in a discussion of another work. More specifically, the title page provides support for the proposed title's extent, whereas the acknowledgments bind the DOI to an object other than the book, applying the two distinct checks defined in Section~\ref{sec:contract}. A fuller title can accordingly be assigned while the book's DOI remains unestablished, with an unassigned identifier preserving the uncertainty that an article-to-book assignment would conceal. The same distinction between field outcomes can be required wherever abbreviated file properties coexist with references in preliminary pages, making the source roles of those observations part of what must be retained when the metadata is assembled.

\paragraph{Author formatting that affects title boundaries and author coverage.}
A byline is the author list printed with an article's title, whose position can help a heuristic locate the title boundary. In \emph{Gait Speed and Survival in Older Adults}, published in \emph{JAMA}, nineteen authors appear one per line with degrees such as MD and MPH after their names; their institutions occur farther down the page in a sidebar, and no DOI is printed. Under this arrangement, a name recognizer removing only some degree abbreviations or requiring a nearby institutional affiliation can miss the author block, leaving an abstract sentence eligible as a title candidate. Successful character recovery can therefore lead to a registry query using that sentence, changing the evidence supplied to lookup before a candidate publication is assessed.

Recovering the printed title permits a registry search, although the corresponding Crossref record contains only one author compared with nineteen in the byline. The shorter registry list introduces a support question under Section~\ref{sec:contract}, for which the source names' positions and degree labels provide evidence of the author extent. Treating the matched record as complete would carry its omission into the representation and preserve it in a subsequent check against that record. The source formatting consequently matters both when locating the title before lookup and when assessing author coverage afterwards, with each use drawing on the observations relevant to its field.

\section{Substantive-content availability in mixed-content PDFs}
\label{sec:study}
Alongside the publication assignments considered in Section~\ref{sec:cases}, a pipeline can assert that the article body is available for subsequent processing, which calls for examination of the content represented by extraction. A scholarly PDF may combine a digitally added access cover with article pages stored as images and readable download notices superimposed on them. Native extraction reads characters encoded as text and can therefore recover the cover and notices without the research paragraphs visible in the images. Under those circumstances, the quantity and apparent readability of the surrounding material can satisfy an acceptance rule even though substantive article content is absent.

To examine acceptance without article-body evidence, we distinguish what extraction returns from the conditions under which that output is admitted for further processing. Document-wide acceptance checks are compared with a check directed at the expected article pages, holding the extracted text fixed so that differences in their decisions concern the evidence required for acceptance. A second native extractor and rendered-page inspection establish the content observations for the cases encountered during validation and the separately selected comparison documents. The principal outcome thus concerns the support assessment in Section~\ref{sec:contract}, asking whether the accepted representation contains evidence from the body scope that subsequent processing is assumed to receive; OCR text quantity supplies an additional descriptive comparison.

\subsection{Corpus and sampling design}
The study draws on a multidisciplinary convenience corpus of 592 scholarly PDFs, comprising journal articles alongside reports, books and manuscripts, with 574 documents forming a fixed sampling baseline and eighteen added subsequently. In checking file identity, we used SHA-256 content checksums to distinguish byte-identical copies from different PDF artifacts; all baseline files matched their recorded checksums, and the collection contained no byte-identical duplicates. This corpus provides the sampling frame for the article-level comparisons below, which use explicitly selected subsets without extending annotation to all 592 documents.

The incident cohort comprised eight journal articles published between 1959 and 1989 in \emph{Marketing Science}, \emph{Management Science}, \emph{Mathematics of Operations Research}, \emph{Operations Research} and \emph{Transportation Science}, with publication years taken from the publisher's stated citations on the access covers. All eight had INFORMS identifiers under DOI prefix \texttt{10.1287/} and contained eight to 24 PDF pages, including the cover. These documents entered the assembled sample before their extraction failures were known, with the missing-body condition emerging during validation and providing the basis for their subsequent examination as failure cases. Their inclusion on that basis supports analysis of the mechanism without supplying an estimate of its frequency in the sampling corpus. The incidents also belong to a larger set of nine sources with paired native and OCR outputs, whose additional document retained substantive paragraphs in its native representation. In order to examine whether restriction to the incidents changes the acceptance result, we include this additional source and report all nine pairs alongside the eight-case cohort. The separate script and audio comparison in Appendix~\ref{app:downstream} uses the eight incidents with common recorded summary-generation settings, while inclusion in the extraction comparison remains independent of those settings.

For comparison, we selected eight PDFs from the fixed baseline using the same publisher prefix and page-count range, excluding all nine sources with paired outputs. Among the 27 eligible documents, selection used the first eight in ascending order of a hash computed from a fixed sampling string and the filename, without filtering on the acceptance-check outcome; the string and selected identifiers appear in Appendix~\ref{app:reproduction}. Publisher and length constrain some differences between the samples, although publication age, scan status and cover format were unmatched, so the comparison does not isolate the independent effect of any one of those characteristics.

\subsection{Extraction procedures and outcome assessment}
We re-executed native extraction on 35 PDFs, comprising the nine sources with paired outputs, the eighteen additions to the sampling baseline and the eight comparison documents, to compare acceptance of newly returned text with decisions in the original processing records. Within this broader execution set, the incident and comparison analyses use the PDF as their unit, with repeated outputs and processing records indexed in Appendix~\ref{app:reproduction}. For each incident, the comparison used the baseline-matched PDF so that the same source bytes underlay the historical and new native outputs, which were compared after removal of processing-log headers and trimming of surrounding whitespace. This source association permits examination of whether the recorded failure can be reproduced, while the historical OCR outputs retain the filename associations recorded during processing. Character counts and OCR-to-native count ratios then describe the quantities returned for each paired source, with conclusions about transcription accuracy or complete body recovery requiring an assessment beyond output size.

Assessing an absence of native body text requires examination of the extracted representation in relation to the source region it is meant to contain. We used pypdf 6.10.0 on every page of each incident and comparison PDF, measuring residual article text after removal of the known publisher download-notice pattern to determine whether the absence persisted under another native implementation. Poppler renderings of the first article page after each access cover supplied the corresponding visual observation of substantive text. Together, these procedures relate extractability to visible page content under the same assessment for both document groups.

Both authors reviewed the incident and comparison documents with assistance from Codex and Claude Code, assessing gross presence or absence of substantive body content through extracted representations and rendered pages. Since the failures had already emerged during validation, their extraction behavior was available to the reviewers. The resulting judgments concern the examined pages and representations, leaving reading order, equation transcription and table fidelity unlabelled. For the nine-input sensitivity analysis, we used recorded acceptance outcomes and checksums of the retained native outputs, inspecting the additional article's substantive paragraphs in its extracted text. Historical OCR transcription fidelity was also unannotated, and the review of selected OCR-based summary passages in Appendix~\ref{app:downstream} concerns a later representation rather than direct evaluation of the OCR text.

\subsection{Acceptance rules and within-document ablation}
The general acceptance rules use text quantity and surface characteristics as indicators that extraction is suitable for further processing. The density rule requires at least 200 extracted characters per page and either five distinct nonempty lines or a denser alternative with at least 300 words and 1,000 characters per page, alongside a minimum-text requirement of 1,500 characters and 300 whitespace-delimited words. Additional checks assess systematic encoding corruption and the distribution of writing systems through a Latin-letter heuristic. These checks can reject short or visibly corrupted output, although their inputs combine publisher material and article text in the same document-wide totals.

The targeted content check uses page markers, labels separating the text extracted from successive PDF pages, to assess whether the expected article pages contribute substantive text after identifiable publisher material is removed. Its page-aware branch first requires at least three access-cover signals on page one, drawn from citation and publication details, publisher identification, access conditions and an instruction to continue to subsequent pages. Given complete sequential page markers, it removes known notices and recurring normalized lines of at most 500 characters appearing on at least $\max(2,\lceil P/2\rceil)$ pages, where $P$ denotes the total page count. If $w_i$ is the residual word count on page $i$, the branch excludes the cover and flags the representation when
\begin{equation}
 \frac{\sum_{i=2}^{P}\mathbf{1}[w_i<50]}{P-1}\geq 0.8
 \quad\text{and}\quad
 \sum_{i=2}^{P}w_i<300,
 \label{eq:bodygate}
\end{equation}
in conjunction with the cover-signal condition. Thus at least 80\% of the post-cover pages must contain fewer than 50 residual words each, and those pages together must contain fewer than 300 residual words. These development-derived thresholds were fixed before the evaluation and express a specific pattern of near-absence across the expected body pages, without estimating the completeness of every paragraph or other article region.

When complete page markers are unavailable, a narrower fallback requires an explicit publisher instruction locating the article on subsequent pages and flags fewer than 300 following words after known notices and marker lines are removed; the page-aware branch takes precedence whenever its markers are complete. Both branches depend on recognizable cover conventions, which restrict the implemented detector's coverage. A non-trigger leaves other forms of missing content outside the detector's assessment, so the rule provides disqualifying evidence for a particular availability assertion without supplying a general certificate of completeness.

Holding the extracted text, page count and other acceptance rules fixed allows acceptance with and without the targeted check to be compared for each document. The ablation therefore assesses the evidence required to admit the supplied native representation, with any improvement through OCR dependent on a subsequent acquisition and content assessment. Selecting OCR as the next route leaves the outcome of that later operation to be established.

\subsection{Results}
Native extraction completed on all 35 re-executed PDFs, and the eight incident outputs exactly matched their historical native text after the stated header removal and whitespace trimming. For all eight incidents, the second extractor returned no residual body text from later pages after download notices were removed, although substantive research text was visible on the rendered first article page. All eight comparison PDFs contained body text that was both visible and extractable under the corresponding checks.

\begin{table}[tb]
\centering
\caption{Native and OCR extraction sizes for the eight incidents, whose DOI suffixes all follow \texttt{10.1287/}. Counts refer to characters in the trimmed extracted text after removing processing-log headers, using the Unicode counting convention specified in Appendix~\ref{app:reproduction}, and expansion is the ratio of OCR size to native size.}
\label{tab:pairs}
\small
\begin{tabular}{lrrrr}
\toprule
DOI suffix & Pages & Native & OCR & Expansion\\
\midrule
\texttt{mksc.8.1.57} & 16 & 3,782 & 49,331 & $13.04\times$\\
\texttt{mksc.8.2.153} & 19 & 4,286 & 65,097 & $15.19\times$\\
\texttt{mnsc.5.2.151} & 8 & 2,686 & 20,197 & $7.52\times$\\
\texttt{moor.3.4.282} & 10 & 2,964 & 23,371 & $7.88\times$\\
\texttt{opre.17.1.36} & 14 & 3,519 & 32,594 & $9.26\times$\\
\texttt{opre.27.5.972} & 11 & 3,154 & 27,874 & $8.84\times$\\
\texttt{trsc.16.2.149} & 24 & 4,955 & 55,623 & $11.23\times$\\
\texttt{trsc.3.3.214} & 20 & 4,411 & 35,847 & $8.13\times$\\
\bottomrule
\end{tabular}
\end{table}

The eight-page article \emph{Game Theory and Cumulative Voting for Corporate Directors} supplied 2,686 native characters from publisher material, exceeding the density threshold despite the absence of article-body text. Across the eight incidents, acceptance persisted when density and line-diversity rules were supplemented by minimum-text, writing-system and encoding checks, all operating on the returned strings without requiring residual content from the expected body pages. Adding the targeted check withheld native acceptance in every case and selected OCR fallback (Table~\ref{tab:ablation}). Since those decisions use unchanged extracted strings, the difference lies in the evidence required from the body region before native processing is accepted.

The additional paired source was Anne Stalsberg's \emph{Scandinavian Relations with Northwestern Russia during the Viking Age: The Archaeological Evidence}, published in \emph{Journal of Baltic Studies} in 1982, whose 30-page PDF supplied 79,016 native characters after trimming and 92,027 OCR characters, an expansion of $1.16\times$. Its native output contains substantive discussion of the geographical region and archaeological finds, providing evidence of body presence with transcription fidelity unassessed. This output passed the general and targeted content checks, so inclusion of all nine paired sources changes acceptance from nine of nine under the general rules to one of nine when the content check is added. The article contributes to this sensitivity analysis because it has paired outputs; it lies outside the publisher and page-count criteria used to select the comparison cohort.

\begin{table}[tb]
\centering
\caption{Native-acceptance decisions under successively extended check configurations, showing the eight missing-body cases and the complete nine-document paired set. The latter also includes Stalsberg's article, whose native output contains substantive paragraphs; the final row changes only the inclusion of the page-aware content check.}
\label{tab:ablation}
\small
\begin{tabularx}{\linewidth}{Yrr}
\toprule
Acceptance configuration & Incidents accepted & All paired inputs accepted\\
\midrule
Density and line diversity & $8/8$ & $9/9$\\
Above, plus minimum text, language, and encoding checks & $8/8$ & $9/9$\\
Above, plus page-aware content-sufficiency check & $0/8$ & $1/9$\\
\bottomrule
\end{tabularx}
\end{table}

None of the eight comparison PDFs was flagged by the targeted check, although two triggered encoding checks that could still require another extraction route. These decisions concern the particular content rule in samples with different selection conditions: the incidents were examined after failures emerged during validation, and the comparison PDFs were unmatched for scan status or publication age. The eight-of-eight incident detections and zero-of-eight comparison flags consequently describe these samples without supplying held-out estimates of sensitivity or specificity.

Across the eight incidents, historical OCR outputs contained 7.52 to 15.19 times as many characters as native extraction, with a median ratio of 9.05 (Table~\ref{tab:pairs}). The ratio records the additional quantity returned by OCR; native-body absence is established through the second-extractor and rendered-page observations. Assessing the accuracy or completeness of the OCR transcription would require examination of its content, which character quantity alone does not provide.

\subsection{Scope of the content-availability result}
In the examined cases, publisher material and research paragraphs contribute to the same document-wide total, allowing a long cover or repeated download notice to compensate numerically for absent article text. Once the access-cover arrangement is identified, counting residual text on the expected body pages prevents surrounding regions from supplying the quantity required of the article body. The same circumstance can recur where a digitally added access sheet precedes another scanned scholarly document, although recognition under unfamiliar cover conventions requires further empirical assessment. This exclusion concerns the contribution of publisher material to body accounting, while the material itself can remain relevant to another assignment: citation text on an access cover can identify an article with an unavailable body, and a first-page journal heading can supply its publication date. The distinction between these uses motivates the next study, which examines what happens when those regions are discarded from text subsequently used to assign metadata.

\section{Publication evidence under task-specific OCR projection}
\label{sec:projectionstudy}
OCR responses can distinguish recognized text through structural blocks, such as main page text, headers and footers, which a serializer selects and arranges for subsequent processing. Excluding repeated running text can make that representation more suitable for body-oriented tasks, giving a practical reason to remove blocks labelled as headers or footers. If publication evidence occurs in those categories, the same selection also changes what reaches identifier or date extraction. The relevance of a block therefore depends on the assertion using it, since a structural label locates the observation without establishing whether the task can dispense with its evidence.

To examine this dependency, we apply two first-page retention policies to the same OCR responses, holding recognition fixed so that the comparison concerns evidence lost during serialization, represented by the projection $P_g(E_{\mathrm{raw}})$ in Section~\ref{sec:contract}. The local analysis assesses which recognized observations reach metadata extraction, while the historical registry outcomes provide a separate, less controlled account of what happens during subsequent resolution.

\subsection{Response sample and paired comparison}
We compared serialization policies using responses from the Mistral OCR 4.1 recognition service for eleven scholarly PDFs, each shorter than 50 pages, drawn from a convenience sample of scanned articles, digitally readable papers and report-like documents. Every document was submitted to OCR regardless of native readability, and its response was reused under both policies so that retention varied with character recognition held fixed. The sample included a scanned copy of Carroll, Field and Jackiw's \emph{Limits on a Lorentz- and Parity-Violating Modification of Electrodynamics}, published in \emph{Physical Review D} in 1990, whose first-page journal heading carries publication information outside the article text. Its placement makes that information available for examining the effect of first-page retention in the paired comparison.

In order to isolate first-page retention from other changes to the recognized text, both policies use the same serializer and the same normalization of escaped underscores. One removes all headers and footers together with margin blocks, while the other retains first-page headers and footers and continues to remove later running furniture and all margin blocks. We apply the same local title and identifier extraction to both resulting representations, with network access disabled and response and implementation checksums recorded. Any difference in the local observations returned by this comparison can therefore be traced to first-page block retention within the fixed text-preparation procedure, independently of the shared character-level repair.

Alongside local extraction, we record selected fields returned by an article resolver that submitted the two representations to a registry through sequential live requests. Because each response depends on the serialized input and the service state at that request, these observations describe subsequent resolution behavior rather than the controlled effect isolated by the local retention comparison. Interpretation also depends on the input and its association with the response: the article resolver was applied uniformly to report-like documents that can require different metadata targets, and source associations use the filenames in the processing records.

\subsection{Publication dates in a first-page masthead}
In Carroll, Field and Jackiw's \emph{Limits on a Lorentz- and Parity-Violating Modification of Electrodynamics}, the first-page masthead, meaning the heading with journal and publication details, supplies the journal name, volume and 1990 publication date. Removing its OCR header blocks leaves the title and a received date from 1989, which refers to an earlier event in the manuscript's submission history. Extraction can consequently encounter a plausible year after the context identifying the publication event has been discarded, even though the surviving received-date label does not support using that year as the publication date.

Under both retention policies, the local title remained unchanged and the explicit-year field remained unassigned, so the measured change concerns available publication evidence without establishing a local correction from a received year to a publication year. In the historical registry comparison, header removal was followed by no accepted match, and retention by a 1990 \emph{Physical Review D} record containing all three authors (Table~\ref{tab:projection}), under the sequential live-query procedure described above. These observations concern different processing stages: retention determines the local evidence available to extraction, and the registry fields describe resolution under the live-query procedure. For the role assessment $R_\Pi$ in Section~\ref{sec:contract}, the masthead supplies the context needed to examine which event a date describes.

\subsection{An identifier lost between recognition and lookup}
The accepted manuscript of Borowiecki's \emph{How Are You, My Dearest Mozart?} places \doi{10.1162/REST_a_00616} in a first-page header region. OCR represents the underscore with an additional backslash used as a formatting escape, which the common normalization step removes before identifier recognition. With the header retained, local extraction returns the full DOI; with the header removed, it returns no DOI because normalization no longer receives the block containing the identifier. The surviving title nevertheless permits resolution to continue through title-based search, giving the two representations different locally available evidence for the subsequent registry request. In the historical comparison, the representation without a locally extracted DOI was followed by a 2013 result, while the representation containing it was followed by the 2017 journal article. These outcomes have to be considered in relation to the sequential live requests that produced them, since both the input representation and service state can affect the returned record; the offline replay fixes the recognized response and establishes the local DOI difference. Retrieval of the journal record then leaves a further question about its relationship to the supplied accepted manuscript, addressed through the separate binding assessment in Section~\ref{sec:comparison}.

\begin{table}[tb]
\centering
\caption{Two examples from the eleven-response comparison in which first-page retention changed the evidence available for metadata assignment. Local extraction uses the same OCR response under both policies, while registry fields describe the separate sequential live-query outcomes. Aggregate results for all eleven responses are reported in the text.}
\label{tab:projection}
\small
\begin{tabularx}{\linewidth}{p{0.28\linewidth}YY}
\toprule
Document and source format & First-page headers/footers removed & First-page headers/footers retained\\
\midrule
Carroll, Field and Jackiw, \emph{Limits on a Lorentz- and Parity-Violating Modification of Electrodynamics} (scanned journal article) & Masthead publication details excluded; local year unassigned; no accepted registry match. & Masthead publication details preserved; local year still unassigned; registry returns the 1990 \emph{Physical Review D} record with three authors.\\
Borowiecki, \emph{How Are You, My Dearest Mozart?} (accepted manuscript) & No locally extracted DOI; registry returns a 2013 record without a journal field. & Local extraction recovers \doi{10.1162/REST_a_00616}; registry returns the 2017 \emph{Review of Economics and Statistics} record.\\
\bottomrule
\end{tabularx}
\end{table}

\subsection{Projection outcomes and their interpretation}
Selected historical metadata fields differed for the two examples above and were unchanged for nine other responses, including unresolved outcomes. In one of those nine, Shkolnik and colleagues' \emph{The On/Off Nature of Star-Planet Interactions}, the recognized title retained a superscript 1 directing the reader to a footnote under both policies, and neither lookup produced an accepted record. Preserving first-page headers therefore left this title-boundary problem in place, providing a further case for the GROBID comparison in Section~\ref{sec:comparison}. Across all eleven responses, the offline comparison reproduces the local serialization and identifier effects, with the registry fields retaining their status as descriptive observations from sequential requests.

In the paired DOI comparison, the identifier has already been recognized when it becomes unavailable to the component that could use it, so repeating extraction on the filtered text leaves the same observation absent. Preparing another projection of the stored response can restore that observation without another recognition request, connecting the corrective operation to the stage at which the evidence was lost. The masthead case extends this requirement to the context of a recovered string, because a year still needs the publication label identifying the event it describes. In this respect, preservation concerns both the observation and the relationship through which its role is assessed. That relationship also connects the retention comparison to the body-availability check in Section~\ref{sec:study}: publication material excluded from article-body word counts can remain relevant to metadata assignment when its location and context are preserved. Section~\ref{sec:implications} develops this assertion-relative treatment of a common source representation after the parser comparison below examines how much field agreement can improve through a stronger extraction component.

\section{Parser comparison and controlled content-availability tests}
\label{sec:comparison}
The preceding comparisons establish what changes when acceptance or serialization is varied on fixed observations, leaving the contribution of the extraction component itself to be examined. We therefore compare the layout-based native heuristic with GROBID under a common input window, using agreement with printed metadata to assess whether a different extractor supplies fields missed by the heuristic. Because a parser can return bibliographic fields and article-body structure in the same response, that agreement leaves a separate question about the content available in a successful output. A controlled experiment varies the encoding of visible article text to examine this question, with metadata agreement and body recovery retaining distinct outcome definitions throughout the comparison.

\subsection{Natural-document sample and reference fields}
We inventoried 75 byte-unique PDFs and retained 69 eligible inputs after excluding one copy whose embedded metadata had been deliberately modified, four documents exceeding the 100-page processing limit and one malformed file. From this eligible pool, we selected documents for source-field annotation by ordering the inputs according to the hash of a fixed seed concatenated with each source checksum, taking the first 24 and adding eight predeclared targeted cases without overlap. The resulting deterministic subset has a selection rule independent of the observed outcomes, while the targeted subset permits closer examination of document types or difficulties already identified for study. Accordingly, we retain the distinction between their inclusion rules when reporting aggregate metadata agreement. This pool and its annotated subsets define the parser comparison, with the missing-body analysis in Section~\ref{sec:study} retaining its own cohort and outcome definition.

The source-field references comprise 32 titles, 29 explicit publication years and eighteen confidently printed primary-work DOIs, transcribed from rendered first pages with native text available to assist inspection. Both authors conducted this review with assistance from Codex and Claude Code, as described in the assistance statement, and the labels and their checksum were fixed before the evaluated predictions were inspected. The reference for each field depends on what can be assigned from the printed source: three ambiguous or manuscript-only years and fourteen uncertain or untranscribed DOI fields remain unscored, while one report has two predeclared acceptable title extents. These decisions define the field and intended role against which agreement is measured, without supplying a complete authority record for every document.

\subsection{Extraction configurations and scoring}
Both comparators receive the first two PDF pages for metadata extraction, with OCR and registry enrichment disabled, so the comparison concerns recovery from the supplied source under that window. GROBID 0.9.1~\cite{grobidsoftware} uses the official CRF-only CPU model described in Section~\ref{sec:related}, pinned by container digest and executed with two CPUs and a 4~GiB memory limit. Header parsing is restricted to pages 1--2, while a separate full-text request records execution coverage and body output. Consolidation, which supplements extracted fields with external metadata, is disabled, and the service has no external network access; requests use finite bounds without retries selected on the basis of their outcomes.

The native comparator applies deterministic rules to extracted text and layout cues to select bibliographic candidates, using the same fixed implementation for all inputs. OCR, registry lookup and an additional generative model for interpreting the first page are disabled, and metadata selection uses the same two-page window. Its year-extraction rule accepts explicit publication labels, making its date coverage dependent on that restrictive recognition rule. Appendix~\ref{app:reproduction} identifies the implementation and runtime used for this restricted extraction configuration.

Title scoring requires exact equality after Unicode decomposition and combining-mark removal, followed by case folding and retention of alphanumeric characters, including digits. These operations remove differences in case, diacritics, whitespace and punctuation, while an appended numeric marker still changes the scored string, with no fitted similarity threshold or repair of evaluated outputs. DOI scoring likewise requires exact agreement with the annotated primary-work identifier, with case ignored, while year scoring compares the first usable publication date in GROBID's bibliographic output with the source label. For dates, the reference policy prefers journal issue year over online-release or copyright dates, thereby fixing the publication event being evaluated when several dates can legitimately describe the same work. To account for both agreement and field coverage under these rules, we retain every source-labelled document in the denominator, including missing values and request failures, and report exact matches alongside nonempty outputs. The resulting DOI counts concern eighteen positive primary-work labels and leave erroneous assignment among the fourteen unlabelled documents outside their measured scope, while the year counts must be considered in relation to both the issue-year reference and the native rule's limited coverage.

\subsection{Field agreement and execution outcomes}
GROBID matched 23 of 24 titles in the deterministic subset, compared with twelve for the native heuristic, while the targeted subset produced four of eight GROBID matches and five of eight native matches (Table~\ref{tab:parsercomparison}). The paired outcomes comprise twelve GROBID-only and one native-only match in the deterministic subset, compared with one and two respectively in the targeted subset, giving total exact-title counts of 27 for GROBID and 17 for the native heuristic across the 32 reviewed inputs. Under the specified normalization and source-field labels, the deterministic subset contains a substantial set of native title errors for which an established extraction component supplies the annotated field.
\begin{table}[t]
\centering
\small
\caption{Agreement with source-field labels, with each parser cell giving the number of exact matches followed by the number of emitted nonempty values in parentheses. The labelled-field denominator $N$ includes missing predictions and request failures, and the two cohorts retain their separate development-data selection rules.}
\label{tab:parsercomparison}
\begin{tabularx}{\textwidth}{lYrrr}
\toprule
Cohort & Field & $N$ & Native & GROBID\\
\midrule
Deterministic & Title & 24 & 12 (24) & 23 (23)\\
Deterministic & Publication year & 24 & 0 (0) & 5 (11)\\
Deterministic & Printed DOI & 16 & 16 (16) & 16 (16)\\
Targeted-only & Title & 8 & 5 (7) & 4 (5)\\
Targeted-only & Publication year & 5 & 0 (0) & 1 (1)\\
Targeted-only & Printed DOI & 2 & 1 (1) & 1 (1)\\
\bottomrule
\end{tabularx}
\end{table}

In Shkolnik and colleagues' \emph{The On/Off Nature of Star-Planet Interactions}, GROBID recovers the main title words but appends the digit 1 that directs the reader to a footnote. The appended marker extends the scored string beyond the title, so the exact-title rule records a disagreement that a looser text-similarity measure could absorb. Its source role explains why the boundary matters: a pointer to a note has entered a field intended to contain the title itself, reproducing the adjacent-text problem considered in Section~\ref{sec:cases}. This field-extent disagreement leaves recognition of the underlying work as a separate question, whose answer is not established by the exact-match score.

Both parsers matched seventeen of the eighteen labelled DOIs, while their year outputs differed in coverage and agreement with the declared issue-year policy. The native rule emitted no values on the 29 labelled inputs, whereas GROBID emitted twelve, of which six matched the source labels and six were earlier. Because an earlier date can refer to online release preceding the journal issue, the direction of these discrepancies alone leaves the event represented by each output unresolved. Their classification therefore requires examination of the dates' source roles, with the measured counts describing agreement with the annotation policy rather than establishing incorrect identification of the work. The same dependence on a specified publication event also governs whether a reference year can be assigned at all: Borowiecki's accepted manuscript, discussed in Section~\ref{sec:projectionstudy}, prints April 2016, while the historical registry outcome describes the 2017 journal publication. We left the manuscript year unscored because it does not unambiguously supply the journal issue year required by the annotation policy. A description of the supplied manuscript and a citation to the final journal article can each require a different date, depending on the recorded target and version, whose reconciliation remains outside the no-consolidation comparison.

Native extraction completed on all 69 eligible inputs, while GROBID returned a successful HTTP 200 status with nonempty TEI body text for 68; the Carroll, Field and Jackiw scan returned HTTP 500 for both header and full-text requests. These service outcomes account for execution across the pool, with the failed scan leaving recovery through OCR outside the tested configuration and field agreement assessed on the 32 annotated documents. Even among successful requests, the presence of some body text does not specify how much of the source article has reached the output. Establishing that relationship requires examination of the returned text against source content, which the following experiment supplies under a controlled change to the text layer.

\subsection{Controlled manipulation of the text layer}
We generated the fictional eight-page article \emph{A Study of Lantern Evidence} in two versions with the same visible access cover and article body. One version encodes all text as native characters; the other renders the seven article-body pages as images while retaining an extractable cover and repeated download footer. This matched construction changes the body content available to native extraction while preserving what a reader can see, isolating the encoding condition underlying the incidents in Section~\ref{sec:study}.

To determine whether a known body passage reaches the parser output, we use the phrase ``Substantive evidence from the lantern experiment'' as a recovery witness, whose presence establishes recovery of at least that passage. Its absence is interpreted alongside the returned body elements, with complete transcription outside what either observation can establish. Alongside the matched pair, a two-page image-only control containing no native text layer examines the service response to that input condition; it is separate from a length-matched ablation of the eight-page cover.

The mixed-content version passed the native density, minimum-text, writing-system and encoding checks despite the absence of the witness from its extraction, while the targeted content rule selected OCR fallback. A second extraction with pypdf 6.10.0 reproduced this disagreement between the general acceptance checks and the body-directed rule. For the same mixed-content PDF, GROBID returned HTTP 200 although its TEI output contained neither article-body text nor the witness; the all-native version returned the witness, and the separate image-only control returned HTTP 500. These service outcomes differ even though substantive text is unavailable through the evaluated native route in both the mixed-content input and the image-only control. Within the matched pair, however, the fixed configuration and visible content permit attribution of the lost body passage to the change in text-layer encoding, while the mixed-content response remains successful. The fully redistributable fixtures thus establish this mechanism under controlled conditions, with their simplified layouts leaving its prevalence across scholarly publications and its resolution by an OCR-enabled system for separate assessment.

The natural-document comparison identifies title errors addressed by stronger extraction, and the controlled mixed-content fixture produces a successful GROBID response with the body-availability requirement unsatisfied. Relating these outcomes requires attention to what each measurement assesses: exact-title agreement concerns a specified bibliographic field, and the witness and TEI body checks concern substantive content reaching the output. A recovered field or retrieved record must then be assigned to the publication represented by the input, bringing in the source-binding and version distinctions from Section~\ref{sec:cases}. The discussion follows this progression from available observations to document assertions and their subsequent use.

\section{Discussion: evidence requirements for document assertions}
\label{sec:implications}
The relationship between available observations and document assertions depends on what an operation changes. In the comparisons above, a revised acceptance rule altered decisions on fixed native text, serialization changed the observations reaching metadata extraction with recognition held constant, and a stronger extraction component supplied titles missed by the heuristic. Those outcomes identify conditions addressed by different operations: further extraction can supply missing observations, a revised projection can restore recognized evidence to a task's input, and comparison with a publication record can examine a candidate's applicability. Drawing on Section~\ref{sec:contract}, we consider how the assessment of each condition determines what an assertion can support and which premises later operations inherit.

\subsection{Sufficiency depends on the assertion and its scope}
Where a publisher cover identifies an article whose body is unavailable in native extraction, the resulting representation can support an identity assignment while leaving body availability withheld. A bibliographic index can use that corroborated identity, whereas a task requiring research content still depends on acquisition and assessment of the body. These uses depend on different properties of the same document representation, and the distinction continues to matter when the extraction component is improved. GROBID's 23 exact titles in the deterministic subset, compared with twelve from the native heuristic, establish that a stronger parser resolves a substantial set of field errors under the measured configurations and thereby changes the observations available for metadata assignment. In the controlled mixed-content PDF, successful service execution nevertheless coexists with an empty article-body representation, leaving the body-dependent task's requirement unsatisfied. Retaining an outcome for each assertion allows these improvements and remaining requirements to be considered together, preserving the basis for task-specific use that would be lost if processing success were assigned to the document as a whole.

A later task can reuse an assessment only within the object, representation and scope to which its observations apply. A check of returned page labels, for example, establishes a sequence without examining the content of those pages, while a recovered witness establishes the presence of a particular passage without accounting for the article as a whole. In each case, a wider content requirement introduces source regions that the earlier check has left unassessed. By retaining the extent of the completed check, the assertion record makes this remaining requirement identifiable when its result is passed to the later operation.

\subsection{Preserving evidence across representations}
The first-page examples give the same source regions different uses within a document representation: publisher material excluded from article-body word counts can still supply a title, journal or publication event needed for metadata assignment. A common extraction can support both uses through different selections, provided that omission from one task's immediate input leaves the source block and its structural context available for the assertions that depend on them. This continued access is consequential in Borowiecki's accepted manuscript of \emph{How Are You, My Dearest Mozart?}, examined in Section~\ref{sec:projectionstudy}, where normalization of an escaped underscore recovers the DOI only when the block containing it reaches the identifier extractor. Once serialization has discarded that block, the same normalization cannot restore the identifier because it no longer receives the characters to be repaired. Preparing another projection of the retained OCR response makes those characters available without another recognition request and, in turn, permits examination of the recovered identifier's object and publication binding. The sequence connects preservation of the located observation to its interpretation, with the applicability of the resulting identifier to the supplied publication remaining a subsequent assessment.

Such changes to serialization produce a different output under the scope $s=(r,U)$ defined in Section~\ref{sec:contract}, requiring availability to be assessed against the intended source regions. A metadata value can survive the transformation unchanged, but reuse of its assessment depends on access to the supporting observations and binding and role premises, or on checking them again. The retained source also matters when interpretation changes, as where a date initially treated as a publication event is recognized as manuscript receipt. Preserving the relationship between source blocks and derived representations permits that interpretation to be reconsidered in context, as well as supporting reassessment when the output itself changes.

\subsection{Publication targets and field-specific authority}
The April 2016 date printed on Borowiecki's accepted manuscript and the 2017 year of its journal record, discussed in Sections~\ref{sec:projectionstudy} and~\ref{sec:comparison}, concern different stages in the publication of the same recognized work. A description of the supplied manuscript can use its printed date, while a bibliography citing the journal article can use its issue year once the relationship between the publications has been established. Selecting a date therefore requires the intended publication and event to be specified, since either value can serve a legitimate purpose under a different target. Recording that target together with the source of the date preserves the basis of the choice, allowing later processing to use it without reconstructing the event from an undifferentiated year.

Agreement about the publication leaves the coverage of its individual fields to be assessed, as in \emph{Gait Speed and Survival in Older Adults}, considered in Section~\ref{sec:cases}, whose printed byline contains nineteen authors while the corresponding registry record contains one. The corroborated record can supply a title and the printed article the fuller author list, provided that the representation retains the supporting observations and the relationship under which they describe the same publication. The identity assessment thereby permits reconciliation of sources whose authority for a particular field still depends on their coverage of it. Authority also depends on whether the observations can be transferred to the intended target, as when a component record correctly describes a figure but requires a parent relationship and source corroboration before contributing article metadata. Similarly, a reprint record can describe a later publication correctly while leaving an assertion about the supplied earlier article unsupported. In each case, the source remains usable for what it describes, with binding and role checks specifying the conditions under which its observations can contribute to the proposed assignment.

\subsection{Acquisition, dependent validation and reassessment}
Choosing an operation for an unresolved assertion depends on where its evidence is unavailable. An identifier discarded during serialization may remain in the stored OCR response, so repeating acquisition with the same filtering policy leaves the loss in place; a reprint candidate requires comparison with the supplied publication, which another request alone does not provide. A service refusal leaves the observations unacquired through that channel, making retry or a channel change a matter for acquisition policy. Table~\ref{tab:actions} connects these conditions to operations addressing the missing evidence, whose results can then be assessed against the assertion they were intended to support.

A citation to \emph{The Physiology of Meditation} generated from the 1989 \emph{Mind of Winter} reprint record can agree with that record even when the supplied PDF is the 1972 article. Both the citation and its validation reference inherit the same record selection, so their agreement examines reproduction of the selected metadata while leaving its source binding untested. Appendix~\ref{app:downstream} considers the corresponding dependency in audio, where comparison with the input script assesses narration fidelity and the script's support in the PDF depends on the earlier document representation. Additional outputs derived from either reference retain its premises, allowing faithful transformation to coexist with an unresolved source assignment or unavailable source content. Because those premises continue into the later outputs, a change to an earlier assignment also determines which assessments require reconsideration: revising a component-to-parent relationship affects metadata attributed through it and subsequent outputs using that metadata, including a citation that remains faithful to a record whose assignment has been rejected. An independently corroborated title need not inherit a change confined to body extraction, since its evidence does not depend on that operation. Recording the observations and premises for each assertion identifies the affected assessments, with the consuming task and acquisition policy determining when they are recomputed.

\begin{table}[tb]
\centering
\caption{Evidence conditions and candidate operations for reassessing document assertions. The operation follows the missing or incompatible evidence identified by the checks, and its result is assessed against the same target and scope or recorded as a new assertion when those change.}
\label{tab:actions}
\small
\begin{tabularx}{\linewidth}{YYY}
\toprule
Evidence condition & Corrective focus & Assertion requiring reassessment\\
\midrule
Readable cover with missing native body & Acquire body evidence while retaining a separate identity assessment & Substantive-content availability\\
Recognized identifier discarded by projection & Retain its location/role and repeat affected identity checks & Identifier and metadata assignment\\
Related record assigned to a different object or publication scope & Inspect typed relations, corroborate the input, and distinguish date roles & Input identity and publication-specific fields\\
Provider refuses or cannot complete acquisition & Preserve acquisition status for policy-controlled retry or channel change & Availability of the evidence channel\\
A citation agrees with the registry record used to generate it & Check that record against the supplied publication & Source binding of the adopted record\\
\bottomrule
\end{tabularx}
\end{table}

Restoring a discarded identifier can supply a component record or a different publication, making a binding assessment possible after the observation has been recovered. The applicability of that record still has to be examined, and body availability retains its own output and region scope. Recording what the restoration has resolved allows processing to continue from the condition that remains open. Whether a sequence of such assessments improves assignment error, coverage or acquisition cost is a question for evaluation of the combined decision procedure, developed in Section~\ref{sec:limitations} alongside the empirical basis of its constituent checks.

\section{Validity, limitations and evaluation priorities}
\label{sec:future}
\label{sec:limitations}
The empirical analyses establish the examined failure mechanisms and outcomes of individual extraction, retention and acceptance operations on which Section~\ref{sec:implications} draws. Establishing an effect on assignment error or acquisition cost would additionally require evaluation of the complete admission policy in Section~\ref{sec:contract}, which has not been tested as a combined procedure. The existing cohorts differ in selection and outcome definition, precluding an overall error rate assembled from their counts. We therefore examine the validity and applicability of each measurement before specifying comparisons through which the policy's effects on error, coverage and resource use could be assessed.

\subsection{Outcome definitions and annotation validity}
The missing-body analysis assesses gross availability under native extraction, and the OCR comparison measures text quantity and retained local observations, with transcription fidelity requiring comparison against the corresponding source regions. The passage review in Appendix~\ref{app:downstream} concerns summaries generated from an extraction, so its reference addresses the later artifact rather than direct OCR fidelity. The intended reference also matters for the parser comparison, where normalized exact agreement uses printed fields defined by title-extent and date policies. Disagreement with an issue year can therefore occur without misidentifying the work, and the positive-only DOI labels leave false assignment on unlabelled documents unmeasured.

Both authors conducted the source review with assistance from Codex and Claude Code, using the models listed in the assistance statement. Extraction failures were examined retrospectively after they emerged during validation; for the 32 annotated parser-comparison documents, the reference fields were fixed before the evaluated predictions were inspected. Those labels encode the declared interpretation of title extent and publication-date roles, so a disagreement about the intended publication target must be distinguished from transcription error even where the printed characters are unambiguous.

\subsection{Selection, controls and attribution}
The eight missing-body cases arose during validation of an assembled sample whose initial inclusion did not depend on prior knowledge of the failures, allowing the observed errors to be examined for their extraction mechanism. All eight belong to one publisher, and the comparison cohort is unmatched for age, scan status and cover layout, limiting attribution of the observed differences to any single document characteristic. The rule's patterns and thresholds were developed in response to validation findings, so decisions on those cases do not establish performance on unfamiliar failures. Including the additional paired article removes the restriction based on downstream summary settings, but its non-trigger under another publisher's format supplies no test of detecting missing body text under that publisher's conventions. Generalization must also account for the convenience selection of the eleven OCR responses and the 69-PDF comparison pool, together with the deliberately simplified text-layer arrangement of the controlled fixtures.

Attribution within each comparison depends on what its design holds fixed. Within-document ablation isolates the addition of the body rule to fixed extractions, and paired serialization isolates first-page retention within a common serializer. Registry outcomes, by contrast, follow sequential live requests and filename-based source associations, with the article resolver also applied to report-like documents, giving these observations a different scope from the fixed-response local comparison. For GROBID, the shared metadata window and absence of OCR and consolidation control those conditions, but the comparison remains between one CPU model configuration and one restricted native heuristic, leaving complete recovery pipelines and other GROBID configurations outside its scope.

\subsection{Evaluation of a combined admission policy}
Assessing the assertion model as an automatic policy requires a comparison in which changed decisions can be attributed to the use of evidence rather than differences in what has been acquired. Alternative admission rules could therefore receive identical recovered observations and frozen registry responses, with binding checks, role interpretation and task-specific projections varied independently. The reference annotations would specify the supplied object and version together with each field's role and scope, relating body-availability labels to the relevant rendered regions for each identified output. Before comparison with those annotations, each policy would declare its positive and disqualifying conditions, including the treatment of unresolved dependencies, so that any change in admission or deferral could be examined against the evidence and rule responsible for it.

Once the use of fixed observations has been assessed, an end-to-end experiment could allow the policies to request additional evidence under matched acquisition budgets, since further OCR or registry requests change both available information and resource use. Testing those decisions on a separately sampled set spanning publishers and document types also requires attention to the relationship between development and evaluation inputs. Versions of the same work would need to remain together when dividing the data, because recurring titles and identifiers can connect manuscripts, articles and reprints across the split. Such grouping addresses reuse within the study's corpus, while possible exposure through a base parser's training data remains a separate matter for audit.

The effect of requiring corroboration depends on which assertions a policy admits as well as how often those admitted values are wrong. Evaluation would therefore report both proportions, retaining deferred and withheld cases alongside acquisition cost and processing delay so that coverage can be considered with error. Correctness alone also leaves the grounds of admission unexamined: a value can be correct without the declared evidence supporting its assignment, while an unresolved value can ultimately prove true. Comparing recorded support with the policy requirements would assess this further property, allowing the reliability of unattended assignment to be considered together with the coverage and resource consequences of its evidence conditions.

\subsection{Methodological reproducibility}
In specifying the characteristics and sampling rules of each document set, together with extraction configurations, acceptance thresholds and field-scoring conventions, we provide procedures that can be applied to comparable scholarly PDFs. These include documents combining native publisher material with image-based article pages, as well as those placing publication evidence in first-page headers. Application to another collection would yield its own outcome counts, while the distinctions between content availability, evidence retention and metadata assignment continue to define what is measured. For examination under fixed conditions, the companion code and original controlled PDFs allow the mechanisms to be investigated with specified inputs, and the document-level measurement records permit recomputation of the reported aggregates. Appendix~\ref{app:reproduction} identifies the inputs and transformations associated with each analysis, maintaining the distinction between reproducing a recorded result and assessing the same mechanism in another collection.

\section{Conclusion}
\label{sec:conclusion}
The assignment of properties to a scholarly PDF depends on how recovered observations relate to the object, publication event or content scope being described. In the eight missing-body cases, publisher material satisfied general extraction checks while article text remained unavailable through native extraction, and a check of residual content on expected body pages changed acceptance for those fixed inputs. The paired OCR comparison locates another condition affecting the use of observations after recognition, where removal of a first-page block discards a DOI recovered by the same local extractor when that block is retained. The separate GROBID comparison examines the contribution of extraction itself, with higher title agreement in the deterministic subset establishing that a stronger component supplies fields missed by the native heuristic under the measured configurations. Its successful response to the controlled mixed-content PDF nevertheless lacks the required article body, leaving availability to be assessed separately from title recovery. Recovery of a field or record also leaves the identity cases dependent on its relationship to the supplied object and publication, whose examination remains outside what exact title agreement alone can establish.

This work brings these requirements into an assertion-level model that specifies binding, role and support checks for the target and scope of a proposed assignment. Recording an unresolved condition identifies the evidence that further acquisition, projection or reconciliation would need to supply, together with the premises inherited by later validation. Through those connections, the model relates evidence available at each stage to the document properties that subsequent tasks can use. The individual comparisons establish the stated mechanisms and check outcomes; the evaluation in Section~\ref{sec:limitations} would determine how combining them affects assignment error, coverage and acquisition cost across a broader collection.

\section*{Data, code, and assistance statement}
The research companion contains sampling records and source checksums together with annotations and document-level measurements, while the standalone reproduction package adds the frozen native implementation and dependencies, the GROBID configuration and parser runners, and original controlled PDFs with their generators. These materials support reproduction of the recorded-result arithmetic and constructed mechanisms without scholarly originals; re-execution on natural documents requires exact hash-matched PDFs obtained with appropriate permissions. The sharing scope reflects this distinction, with scholarly PDFs and raw source text or XML excluded alongside rendered source images, personal download stamps and local path mappings. For further source review, the package includes a template for recording field transcriptions and their publication roles, with Appendix~\ref{app:reproduction} specifying the source associations and transformations underlying each analysis.

Both authors conducted the source review with assistance from Codex, using GPT 5.6 and GPT 6 Astra, and Claude Code, using Fable 5 and Opus 5.5. The review procedures and outcomes are described in Sections~\ref{sec:study} and~\ref{sec:comparison}, while Codex also assisted with calculations and manuscript preparation. The retrospective measurements used stored extraction artifacts and local re-execution without new OCR, summary-generation or speech-synthesis provider requests; manuscript preparation and reference checking were separate activities.

\appendix
\section{Study materials and reproduction procedures}
\label{app:reproduction}
Recomputing the reported outcomes requires each source document to remain associated with its observations and the transformations applied to them. The unit is a PDF with paired text representations in the missing-body study, a structured OCR response subjected to two retention policies in the projection study, and a source document processed under fixed extraction configurations in the parser comparison. The study materials and companion code preserve these associations, which the following descriptions specify for reproduction or application to another collection.

\subsection{Source observations for the identity cases}
The examples in Section~\ref{sec:cases} use the title and publication information visible in the source together with the identifiers and relationships returned by metadata lookup. The figure and supplement cases distinguish a registered component from its containing article, while the reprint case compares the publication information printed on the supplied article with the record retrieved by title. For the report and book examples, the location of a title in a cover, contents entry or formal title page determines its evidential role, and the byline example compares the printed author list with the names supplied by the registry. These observations support the case mechanisms without supplying a paired effectiveness estimate for a complete automatic recovery policy.

The Crossref figure record cited in Section~\ref{sec:cases} was checked on 14 November 2026 to verify the registry origin and parent identifier of its \texttt{is-component-of} field, with selected response fields stored in \path{updates/2026-11-14/crossref-component-reference-check.json}. This lookup documents the relationship used in the example independently of the extraction experiments. Extending the case to another document that cites the figure is conditional, with the required binding check concerning that document's connection to the parent article.

\subsection{Missing-body sample and native extraction}
The inventory identifies the 592-PDF sampling collection, comprising the 574-document baseline used for comparison selection and eighteen additions; publication years and journal names for the eight incident articles are taken from publisher citations in \path{updates/2026-11-14/methods-corpus-characterization.json}. Processing records describe a different unit, with 669 reports associated with 534 source filenames, 666 saved extractions and 628 summary records. Repeated processing contributes to these artifact counts without creating another PDF-level observation, preserving the distinction between the document collection and the operations represented in the inventory.

Cohort membership and native/OCR pairing are specified in \path{inventory.json}, \path{runs.json} and \path{pairs.json}, with source-review observations in \path{annotations.json}. The acceptance sensitivity analysis uses all nine paired sources because its extracted text and outcomes are independent of downstream summary-generation settings. For the comparison in Appendix~\ref{app:downstream}, the eight incident pairs share common settings, and the additional article has a different summary configuration. The character counts describe the native and OCR outputs as recorded, retaining the pairing without treating it as a controlled OCR-provider experiment.

Comparison selection hashes the fixed string \texttt{aboot-pdf-retrospective-2026-09-27/} followed directly by each eligible filename, then selects the first eight in ascending hash order. The string is a sampling seed, whose spelling fixes the ordering without supplying document-content information. The selected DOI suffixes under \texttt{10.1287/} are \texttt{stsc.2022.0105}, \texttt{orsc.1050.0157}, \texttt{mnsc.1040.0273}, \texttt{orsc.2022.17112}, \texttt{isre.2023.0491}, \texttt{opre.2024.1043}, \texttt{serv.1.4.225} and \texttt{mnsc.2023.00320}, with all 27 eligible candidates recorded for recomputation of membership.

Native extraction used \texttt{pdf-parse} 2.4.5 under Node.js 24.15.0, with pypdf 6.10.0 supplying the second extraction and Poppler rendering the inspected source pages. Source checksums appear in \path{replay-provenance.json}; native outputs and acceptance decisions are recorded in \path{native-replay.json} and \path{native-comparison.json}, and second-extractor observations in \path{independent-parser.json} and \path{independent-comparison.json}. Table~\ref{tab:pairs} counts Unicode code points after removing processing-log headers and trimming surrounding whitespace, while the JavaScript acceptance functions use their original string representation and page counts. The later-page body assessment removes the specified publisher download-notice pattern before examining the residual text.

The scripts \path{audit.py} and \path{pairs.py} reconstruct the inventory and pair associations, \path{replay.mts} applies native extraction and the acceptance rules, and \path{pdf_checks.py} performs the second extraction and page rendering. Aggregate calculations are recorded in \path{results.json} and \path{evidence.ipynb}, permitting each reported quantity to be traced to its document-level inputs. The companion's \path{data/paired-extraction-sensitivity.json} additionally records all nine paired sources and their native-acceptance outcomes, with output checksums verified against the retained text; \path{src/check_paired_sensitivity.py} recomputes the full-set column of Table~\ref{tab:ablation} and checks the incident rows against the existing eight-case measurements.

\subsection{Fixed-response projection and acquisition checks}
The projection analysis uses eleven OCR responses stored as structured page blocks, with \path{updates/2026-11-11/ocr-projection-replay.json} recording response checksums, serialized-text checksums and locally extracted fields under both retention policies. The same records report the selected fields returned by the sequential live registry requests, which have the observational scope specified in Section~\ref{sec:projectionstudy}. Response-to-document associations use the filenames in the processing records, while the audit records candidate-PDF checksums separately. The shareable measurements exclude raw OCR text that can contain personal download stamps.

Acquisition-status checks concern whether an operation supplies observations for a further assessment, which determines whether projection can be considered at all. In the OCR-refusal example underlying Section~\ref{sec:implications}, classifying a refusal as insufficient source content suppressed another acquisition attempt, although the service outcome left the document's recoverability unresolved. Prescribed-input tests examine the handling of refusal, timeout and transport conditions in order to retain that distinction, while page-accounting tests examine whether returned page labels occur once and in the requested order. The tests therefore assess the classification and sequence information used to decide what can be checked next, with text fidelity within returned pages and service-failure frequency in a document population remaining outside their measured scope.

\subsection{Parser configurations and result reproduction}
The standalone companion \path{pdf-ingestion-repro-2026-11-11} specifies source selection in \path{data/corpus.json}, the extraction and scoring protocol in \path{config/protocol.json}, and the reference-label freeze in \path{annotations/labels-freeze.json}. The native comparator is the implementation at revision \texttt{96138bf53491}, with individual source-file checksums in \path{data/native-snapshot.json}; the GROBID configuration is identified by its complete container-image digest and request parameters. These identifiers distinguish the evaluated implementations from later changes to either parser.

Field predictions and paired outcomes appear in \path{results/evaluation.json}, while parser result files preserve execution status for all 69 eligible PDFs. The script \path{src/check_bundle.py} recomputes the reported aggregates from the included records and checks their correspondence with the package manifest, \path{MANIFEST.sha256}. For re-extraction of the same natural documents, \path{src/locate_inputs.py} identifies permitted source copies by exact checksum, ensuring that an altered PDF or another edition is not silently substituted.

The fictional PDFs in Section~\ref{sec:comparison} are generated by \path{src/generate_fixtures.py} and examined by \path{src/check_fixtures.py} together with the parser runners, allowing the text-layer mechanism to be tested independently of the natural-document corpus. Alongside this controlled execution, \path{data/historical-measurements.json} permits earlier aggregates to be recomputed without raw article text. Further source review is supported by a template recording field transcriptions, publication roles and rendered-page references, so additional annotations can be compared under the same definitions.

\section{A downstream application example}
\label{app:downstream}
Audio summarization provides a downstream setting in which validation uses a reference produced from an earlier document representation. A summary written from extracted PDF text is supplied to speech synthesis, after which automatic speech recognition transcribes the audio for comparison with that script. By using the script as its reference, the final check assesses correspondence between representations whose source content was determined before narration. Support for the script in the scholarly PDF must therefore be examined through the text made available to generation.

The downstream comparison uses the eight missing-body cases in Section~\ref{sec:study}, whose paired summaries share the recorded generation settings, while that section's extraction-acceptance analysis includes all nine paired sources. The native-text-based scripts for the eight incidents contained 403--570 words, with a median of 521, and acknowledged that substantive source content was unavailable; one also supplied general exposition inferred from the title. For each corresponding OCR-based summary, a selected passage contained research-specific content corroborated on the visible first article page, as recorded in \path{annotations.json}. That review concerns selected generated passages, leaving exhaustive claim grading and direct assessment of OCR transcription fidelity outside its scope. To assess the subsequent narration, the audio check used each script as its reference and measured word-error rate, defined as the word edits required to align the recognized audio with the script divided by the script's word count. Under this comparison, all eight audio outputs produced from the native-text scripts were marked as passing, with a median word-error rate of 1.1\%, and no manual review was requested for those outputs. The passing status therefore describes the audio check's decision relative to its script, separately from the authors' review of the source documents and summary passages.

The passing audio checks use scripts that already acknowledge missing substantive content, so agreement with their narration leaves that absence in the source representation unresolved. Narration fidelity and source support for a summary require different observations within the assertion model, despite their shared dependence on upstream extraction. This dependency can recur when another downstream format is validated against an intermediate representation containing an unverified source assignment. The comparison examines fidelity to that reference, leaving corroboration against the source as an additional assessment.

\end{document}